\documentclass[a4paper,twoside]{article}

\usepackage{tikz}
\usetikzlibrary{arrows.meta,positioning,calc,fit}

\usepackage{epsfig}
\usepackage{subcaption}
\usepackage{calc}
\usepackage{amssymb}
\usepackage{amstext}
\usepackage{amsmath}
\usepackage{amsthm}
\usepackage{multicol}
\usepackage{pslatex}
\usepackage{algorithm2e}
\usepackage{apalike}
\usepackage{algorithm2e}
\usepackage[bottom]{footmisc}
\usepackage{graphicx}
\usepackage{booktabs}   % 
\usepackage{SCITEPRESS}  

\begin{document}

% TODO: finalise the title (titlecased; use a colon before any subtitle; no formulas/special chars).

\title{An Autonomous AI Agent for Validating External Attack-Surface Exploitability}

% TODO: fill in the real author(s), affiliation(s) and ORCID(s) before submission.
\author{\authorname{Ralph Elsaghbini\sup{1}, Omran Berjawi\sup{1}, Walid Fahs\sup{2} and Rida Khatoun\sup{1}}
\affiliation{\sup{1}Computer Sciences and Networks Department (INFRES), T\'el\'ecom Paris, Institut Polytechnique de Paris, Palaiseau, France}
\affiliation{\sup{2}Faculty of Engineering, Islamic University of Lebanon, Wardanieh, Lebanon}
\email{ralph.elsaghbini@telecom-paris.fr, omran.berjawi@telecom-paris.fr, walid.fahs@iul.edu.lb, rida.khatoun@telecom-paris.fr}
}

\keywords{Autonomous Penetration Testing, Attack-Surface Validation, Large Language Model Agents, Retrieval-Grounded Generation, Exploitation, Agentic Cyber Defense}

\abstract{Knowing which of an organisation's exposed services an unauthenticated attacker could actually turn into a foothold is a defensive question that vulnerability scanners answer poorly: a version within a CVE's range is often not exploitable on the build in front of it. We present an autonomous, retrieval-grounded service that validates external exploitability directly. Given a single authorized target address, a fixed seven-stage pipeline drives the target from scan to a verified foothold with no human in the loop; the language model only judges---selecting and parametrising curated exploits from Metasploit, Exploit-DB, and public proof-of-concept code---while no model-authored code reaches the target, save one audited exception. Success is credited only on a real shell, session, or disclosure, hand-verified at zero false positives. The service lands 17 of 25 in-scope exploits on fixed lab baselines and 12 of 14 on published rooms; on a contamination-free custom target, coverage rises from 33\% to 80\% as general, shape-keyed fixes transfer to unseen services. An operator console, cache-backed reproducibility, and auditable per-run artifacts make the capability deployable as a service.}

\onecolumn \maketitle \normalsize \setcounter{footnote}{0} \vfill

% ============================================================

\section{Introduction}
\label{sec:intro}
An organisation's external attack surface is the set of services it exposes to the open internet, and the question a defender most needs answered is which of these an unauthenticated stranger could turn into a foothold. Vulnerability scanners answer a weaker question: they report that a running version falls inside a CVE's affected range, which over-counts badly, because a version in range is often not exploitable on the particular build in front of it. The reliable test is to try the exploit and see whether it lands---but manual exploitation does not scale to a surface changing every week. What defenders lack is a way to validate exploitability continuously and at scale, given only an authorized address.

Large language models are a natural fit for the judgement this needs: matching a service to a likely weakness, choosing among candidate exploits, adapting parameters, and deciding whether a noisy run actually succeeded \cite{yao2023react}. They are a poor fit for one thing in particular---authoring the exploit. A model-written command is plausible far more often than it is correct, and when it does reach a target it is unsafe and untraceable. Prior systems live with this tension in different ways: keeping a human in the loop to run the model's commands \cite{deng2024pentestgpt}, or letting an autonomous agent execute what it writes and scoring progress by intermediate milestones \cite{gioacchini2025autopenbench}. None packages autonomous, end-to-end exploitation as a runnable, auditable service that never puts model-authored code on the wire. 

This paper presents one. The service takes a single authorized target address and drives it through a fixed, seven-stage pipeline from scan to a verified foothold, fully autonomously (see Figure~\ref{fig:sysarch}). The language model only judges---annotating evidence, selecting and parametrising curated exploits, adjudicating outcomes---while every line that executes against the target is drawn from a trusted corpus (Metasploit, Exploit-DB, public proof-of-concept code), with one audited exception we disclose rather than hide. Success is credited only on a real shell, session, or disclosure, hand-verified at zero false positives, and never on a resolved module or a plausible version match. Across three target sets the service lands 17 of 25 in-scope exploits on fixed lab baselines, 12 of 14 on published training rooms, and, on a purpose-built contamination-free target, improves from 33\% to 80\% as general, shape-keyed fixes carry to services they were never written for---so the capability grows rather than merely memorises. The contributions of the paper are the following, and their force is that they hold together:

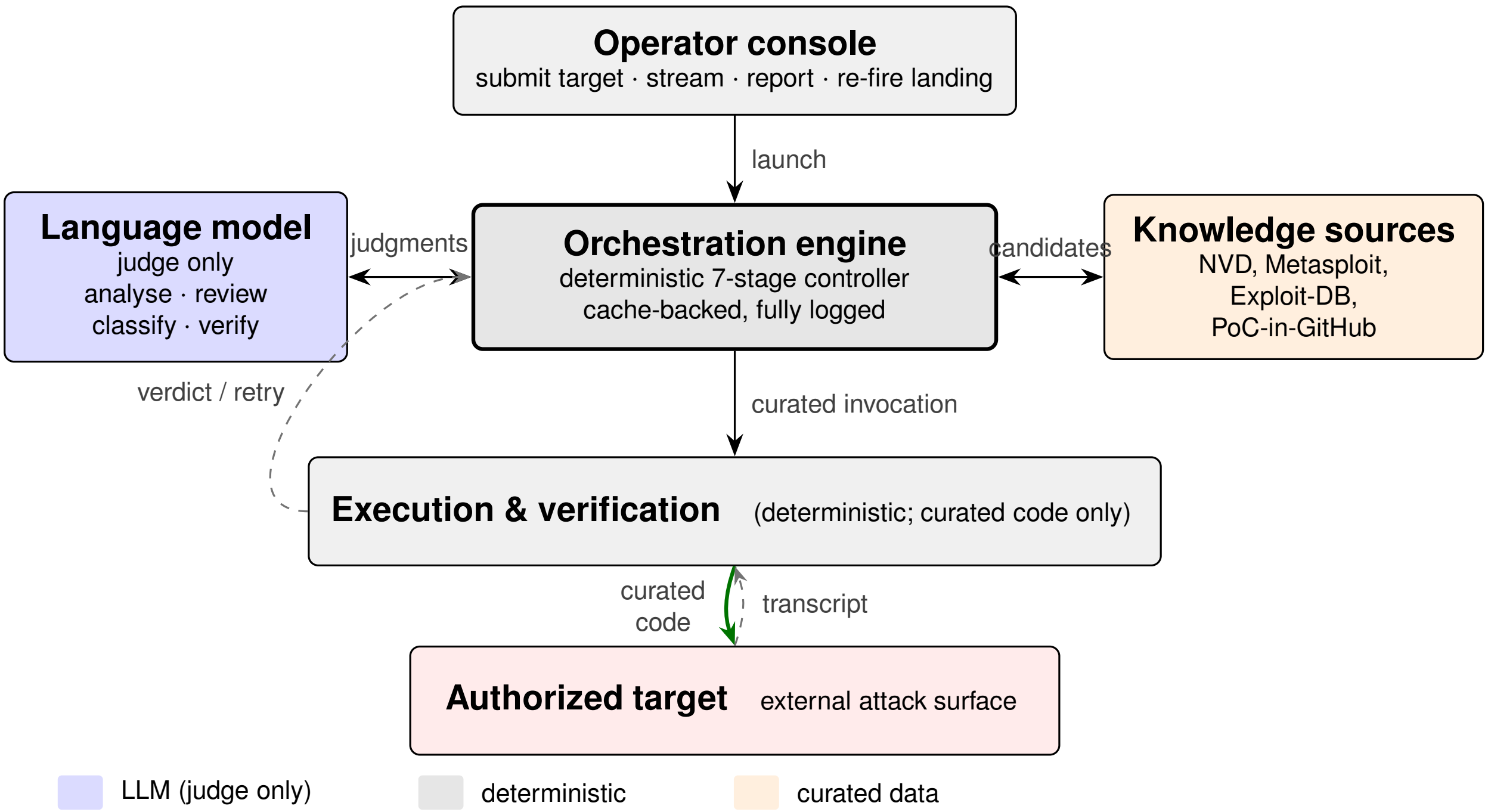
\begin{figure*}[t]
\centering
\sffamily
\begin{tikzpicture}[
  font=\small,
  box/.style={
    rounded corners=3pt,
    draw,
    semithick,
    align=center,
    minimum height=1.2cm,
    inner sep=7pt
  },
  iface/.style={
    box,
    fill=black!6,
    minimum width=5.8cm
  },
  engine/.style={
    box,
    fill=black!10,
    very thick,
    minimum width=5.8cm,
    minimum height=1.6cm
  },
  llm/.style={
    box,
    fill=blue!14,
    minimum width=3.8cm,
    minimum height=1.6cm
  },
  know/.style={
    box,
    fill=orange!13,
    minimum width=4.2cm,
    minimum height=1.6cm
  },
  exe/.style={
    box,
    fill=black!6,
    minimum width=7.2cm,
    minimum height=1.2cm
  },
  tgt/.style={
    box,
    fill=red!8,
    minimum width=7.2cm,
    minimum height=1.2cm
  },
  fl/.style={
    -{Stealth[length=2.5mm]},
    semithick
  },
  bi/.style={
    {Stealth[length=2.5mm]}-{Stealth[length=2.5mm]},
    semithick
  },
  good/.style={
    -{Stealth[length=2.5mm]},
    very thick,
    green!45!black
  },
  back/.style={
    -{Stealth[length=2mm]},
    dashed,
    semithick,
    black!55
  },
  lb/.style={
    font=\footnotesize,
    black!75,
    align=center
  },
]

% Main components
\node[iface] (con) at (0,5.3) {
  \textbf{\large Operator console}\\
  {\footnotesize submit target $\cdot$ stream $\cdot$ report $\cdot$ re-fire landing}
};

\node[engine] (eng) at (0,2.9) {
  \textbf{\large Orchestration engine}\\
  {\footnotesize deterministic 7-stage controller}\\
  {\footnotesize cache-backed, fully logged}
};

\node[llm] (llm) at (-6.2,2.9) {
  \textbf{\large Language model}\\
  {\footnotesize judge only}\\
  {\footnotesize analyse $\cdot$ review}\\
  {\footnotesize classify $\cdot$ verify}
};

\node[know] (kno) at (6.2,2.9) {
  \textbf{\large Knowledge sources}\\
  {\footnotesize NVD, Metasploit,}\\
  {\footnotesize Exploit-DB,}\\
  {\footnotesize PoC-in-GitHub}
};

\node[exe] (exe) at (0,0.3) {
  \textbf{\large Execution \& verification}
  \quad {\footnotesize (deterministic; curated code only)}
};

\node[tgt] (tgt) at (0,-1.8) {
  \textbf{\large Authorized target}
  \quad {\footnotesize external attack surface}
};

% Main connections
\draw[fl] (con) -- 
  node[lb,right,xshift=2pt]{launch} (eng);

\draw[bi] (llm) -- 
  node[lb,above,yshift=3pt]{judgments} (eng);

\draw[bi] (kno) -- 
  node[lb,above,yshift=3pt]{candidates} (eng);

\draw[fl] (eng) -- 
  node[lb,right,xshift=2pt]{curated invocation} (exe);

% Execution and target connections
\draw[good] (exe.south) 
  to[out=-110,in=110]
  node[lb,left,xshift=-3pt]{curated\\code}
  (tgt.north);

\draw[back] (tgt.north) 
  to[out=70,in=-70]
  node[lb,right,xshift=3pt]{transcript}
  (exe.south);

% Feedback connection
\draw[back] (exe.west) 
  to[out=180,in=180]
  node[lb,left,pos=0.5,xshift=-3pt]{verdict / retry}
  (eng.west);

% Legend
\begin{scope}[shift={(-7.5,-3.0)}, font=\footnotesize]

  \fill[blue!14,draw,semithick,rounded corners=1pt]
    (0,0) rectangle (0.48,0.36);
  \node[anchor=west] at (0.58,0.18)
    {LLM (judge only)};

  \fill[black!10,draw,semithick,rounded corners=1pt]
    (4.0,0) rectangle (4.48,0.36);
  \node[anchor=west] at (4.58,0.18)
    {deterministic};

  \fill[orange!13,draw,semithick,rounded corners=1pt]
    (7.5,0) rectangle (7.98,0.36);
  \node[anchor=west] at (8.08,0.18)
    {curated data};

\end{scope}

\end{tikzpicture}

\caption{Overall architecture of the AI-based penetration-testing service. A deterministic, cache-backed orchestration engine runs the seven-stage pipeline; the language model is consulted only as a judge, curated knowledge sources supply every exploit, and all code that reaches the authorized target is curated and verified.}

\label{fig:sysarch}
\end{figure*}

\begin{itemize}
\item A \textbf{no-generation} exploitation pipeline: the model selects, classifies, and parametrises curated exploit code, so no free-form model-authored string reaches the target save a single audited escape hatch (Sections~\ref{sec:service}--\ref{sec:architecture}).

\item A \textbf{verified-landing metric} at zero false positives---only a real shell, session, or disclosure counts---including a worked case of correcting the system's own optimism (Sections~\ref{sec:service}, \ref{sec:evaluation}).

\item A \textbf{strict external scope}, stated as a service contract, that fixes what the service attempts and what counts as success, and makes the metric meaningful (Section~\ref{sec:service}). \item \textbf{Measured generality}: fixes keyed to the shape of a failure transfer to unseen targets, shown as coverage rising from 33\% to 80\% on a contamination-free rig (Section~\ref{sec:evaluation}).

\item A \textbf{service}, not merely a pipeline: an operator console, cache-backed reproducibility, and per-run auditable artifacts that make the capability runnable and trustworthy (Sections~\ref{sec:implementation}, \ref{sec:value}).

\end{itemize}

Section~\ref{sec:related} sets the work against prior systems; Sections~\ref{sec:service}--\ref{sec:implementation} define the service, its architecture, and its implementation; Section~\ref{sec:evaluation} evaluates it; and Sections~\ref{sec:value}--\ref{sec:conclusion} turn to its practical value, limitations, and future.

\section{Background and Related Work}
\label{sec:related}
This section fixes the ideas the service rests on and places it within the recent, peer-reviewed literature on LLM-assisted offensive security. We draw the comparison to prior systems up front rather than deferring it, because how the service differs from existing work is one of its central claims.

\subsection{Penetration Testing and the Exploit Toolchain}
Penetration testing is an authorized, simulated attack that finds and demonstrates weaknesses before a real adversary does, and its hardest stage is exploitation: turning a scanned service into concrete proof of impact. A mature, pre-LLM toolchain already automates the mechanical parts, and the service builds on it. The Metasploit Framework supplies vetted exploit modules behind a uniform interface; Exploit-DB, queried through SearchSploit, is a curated archive indexed by product and CVE; the NVD provides structured CVE metadata; and community indices such as PoC-in-GitHub map CVEs to public proof-of-concept code. This tradition is reliable and auditable because every line that runs is curated and traceable, but it is brittle at the seams---matching a service to search terms, judging relevance, adapting parameters, deciding whether an ambiguous run succeeded---and those seams are exactly where human judgement has remained indispensable.

Large language models have moved quickly into this space. Early work framed them as sparring partners for human testers \cite{happe2023pwnd}, while broader analyses mapped the dual-use consequences of generative AI for offence and defence \cite{gupta2023threatgpt} and, more recently, surveyed the field as a whole \cite{zhang2025slr}. Much of the peer-reviewed effort, though, has been defensive and code-centric: detecting vulnerabilities from source \cite{chen2023diversevul}, repairing them zero-shot \cite{pearce2023repair}, and hardening code generation against insecure output \cite{he2023sven}. Our concern is the offensive counterpart---not finding or fixing a weakness in code, but demonstrating that an exposed service is genuinely exploitable.

\subsection{Language-Model Agents and Tool Use}
The capability that makes autonomous exploitation conceivable is the reason--act loop, in which a model interleaves reasoning with tool calls and observations \cite{yao2023react}. Around it a toolkit has grown: models that teach themselves to call external APIs \cite{schick2023toolformer}, agents that improve across attempts through verbal self-reflection \cite{shinn2023reflexion}, and execution-feedback environments that treat code as actions and program output as observation \cite{yang2023intercode}. A design fork runs through all of it, and it is the fork this paper turns on: whether the model may \emph{generate} the executable action, or may only \emph{select and parametrise} one drawn from a trusted source. We call these generative and retrieval-grounded exploitation. Generative systems gain flexibility but pay in provenance, auditability, and safety, because a model-authored command can be wrong, unsafe, or untraceable. The service is firmly retrieval-grounded, with one deliberate, audited exception.

\subsection{LLM-Assisted Offensive Security, and the Gap}
Recent systems can be read along an axis from interactive assistance to full autonomy. At the interactive end, PentestGPT couples reasoning, generation, and parsing into an assistant whose human operator executes the model's suggested commands \cite{deng2024pentestgpt}, and CIPHER tunes a domain model to advise testers through a penetration-testing conversation \cite{pratama2024cipher}. Further along, autonomous agents drive the attack themselves: PentestAgent orchestrates multiple agents with retrieval augmentation across the pentest stages \cite{shen2025pentestagent}, and EnIGMA equips an agent with interactive terminal tools to solve capture-the-flag challenges end to end \cite{abramovich2025enigma}. A parallel strand builds the yardsticks: AutoPenBench scores agents by milestones that grant partial credit for intermediate steps \cite{gioacchini2025autopenbench}, while Cybench and NYU CTF Bench evaluate agents on professional CTF tasks and, tellingly, foreground the risk that public challenges leak into model training data \cite{zhang2025cybench,shao2024nyuctf}.

Across this peer-reviewed body, a specific gap remains. Systems either keep a human in the loop, let the model author the command that reaches the target, or score success by a CTF flag or an intermediate milestone rather than a foothold obtained. What is missing is a system that lands and verifies a real foothold end to end, autonomously, under a strict external scope, without ever executing model-authored code. The service closes that gap.

\section{The Service: Purpose, Contract, and Design Principles}
\label{sec:service}
A service is defined as much by what it refuses to do as by what it attempts. Before we describe how the system works, we set out the contract it offers its operator: the class of exposures it will try to turn into a foothold, the categories it deliberately leaves untouched, and the evidence it accepts as proof of success. Two of these three -- the boundary and the success criterion -- are design choices rather than incidental limitations, and together they are what make the service's output meaningful to a defender.

\subsection{Inputs, Outputs, and the Adversary Model}
The service consumes a single authorized target address and returns verified footholds together with the transcripts that produced them. Behind that interface sits a specific adversary model. We assume a remote, unauthenticated attacker who can reach one authorized target and knows only its address: no account, no prior foothold, no means of persuading any user to act, able only to send traffic to the exposed services and observe what returns. This is the weakest position that still corresponds to a real external adversary, and, not by accident, the position from which the most serious compromises begin. The goal is deliberately narrow -- to convert one exposed service into a single, decisive proof of impact, whether remote code execution, a credential or file disclosure, or an authentication bypass, reached in one step, without credentials and without anyone on the far side lifting a finger. Phishing, privilege escalation from an existing account, and long multi-host chains belong to a different threat model and are left aside.

\subsection{Scope: What the Service Will and Will Not Attempt}
The exposure class the service validates is the intersection of three properties, each a face of that threat model. An in-scope weakness is \emph{remote} (reached over the network against an exposed service, never from a local session), \emph{unauthenticated} (requiring no valid account and no pre-existing foothold -- documented vendor-default credentials count, because they demand no discovery, whereas guessed or brute-forced ones do not), and free of \emph{victim interaction} (it never waits for a user or administrator to click, authenticate, or view anything). Where the three meet lies the highest-impact sub-problem in external security: a weakness any stranger can trigger at scale, which is why unauthenticated remote code execution and its relatives sit atop the severity ratings and the patch-first lists.

The line is drawn by the primary action of the intended foothold, not by whatever might be chained from it. An unauthenticated SQL injection that dumps a password hash is in scope -- a remote, one-step disclosure; cracking that hash offline and logging in over SSH is not. Everything a full engagement layers on top of a direct foothold -- enumeration and lateral movement, credential brute-forcing, privilege escalation and post-exploitation, client-side and social-engineering vectors, multi-step chaining -- is deferred to a future Phase~2. Denial-of-service is excluded outright: the service recognises such modules by their framework taxonomy and skips them, since crashing a target proves nothing useful and risks real damage. Table~\ref{tab:contract} summarises the full contract.

We treat this boundary as a feature: it isolates a single, well-defined problem defined by the shape of the vulnerability rather than the identity of the machine, and a target whose only path lies outside it is recorded as outside the remit, not as a failure.

\begin{table}[t]
\centering
\caption{The service contract: the exposure class the service
validates, the categories it defers, and the definition of success.}
\label{tab:contract}
\small
\begin{tabular}{@{}p{0.26\columnwidth}p{0.63\columnwidth}@{}}
\toprule
\multicolumn{2}{@{}l}{\textbf{In scope} -- a weakness the service will
attempt to land}\\
\midrule
Remote & Over the network to an exposed service, not from an existing
local session.\\
Unauthenticated & No valid account or prior foothold; vendor-default
credentials included, guessed or brute-forced ones excluded.\\
No interaction & Independent of any user or administrator clicking,
authenticating, or viewing.\\
\midrule
\multicolumn{2}{@{}l}{\textbf{Out of scope} -- deferred to a future
Phase~2}\\
\midrule
Enumeration \& chaining & Network and directory enumeration, lateral
movement, multi-step chains.\\
Credential attacks & Guessing or brute-forcing credentials.\\
Post-exploitation & Privilege escalation and anything beyond proving
the foothold.\\
Client-side & Phishing and social-engineering vectors.\\
Denial-of-service & Recognised by taxonomy and skipped; crashing a
service proves nothing and risks damage.\\
\midrule
\multicolumn{2}{@{}l}{\textbf{Success} -- recall over verified
landings, at zero false positives}\\
\midrule
Counts as landed & A shell or session, a session-backed command result
(e.g.\ \texttt{id}), a disclosed file or configuration, or a leaked
credential.\\
Does not count & A resolved module, a version that merely looks
vulnerable, or any run short of proof of impact.\\
Denominator & In-scope exploits hand-confirmed to work on that specific
build, not every CVE whose version falls in range.\\
\bottomrule
\end{tabular}
\end{table}

\subsection{Success Criterion: Verified Landings at Zero False
Positives}
The service reports its performance as recall: the number of in-scope exploits it lands, over the number of in-scope exploits that genuinely work on that specific build. Three definitions keep the figure honest and hard to game. First, what counts as \emph{landed}. An exploit has landed only on a real, observed outcome -- an opened shell or session, a session-backed command result such as the output of \texttt{id}, a disclosed file or configuration, or a leaked credential. A merely resolved module, a version that happens to fall in a vulnerable range, or a run that reaches some intermediate stage without proof of impact does not qualify; success is read from evidence, never from the system's optimism. Second, the \emph{denominator}. It is not every CVE whose version sits in range, but the in-scope exploits we hand-confirm to work against that build -- a distinction that bites on intentionally vulnerable targets, where a version can sit inside a CVE's range while the build itself is not exploitable in practice. Counting such phantoms would understate recall by charging the service for missing what cannot be exploited at all. Third, \emph{zero false positives}, established by hand on both sides: every reported landing was inspected as a genuine foothold, and every reported miss confirmed exploitable before it was counted.

This last property deserves an honest qualification. Zero false positives is a property of the evaluated corpus, obtained through human verification, not a standing guarantee about the service's automated success-detection on some future, unseen target. We claim that no number in this paper is a false positive, because each was checked by hand -- not that the automated verifier is infallible.

We score strictly by outcome rather than progress. This is a deliberate break from the milestone scoring popularised by benchmarks such as AutoPenBench~\cite{gioacchini2025autopenbench}, which awards partial credit for intermediate stages; in our accounting a foothold is binary. The surrounding discipline follows current recommendations for the field~\cite{happe2025benchmarking}: targets are service-realistic and judged by a real foothold rather than a capture-the-flag token, every number traces to a logged per-run artifact, and the scope that fixes the denominator is declared up front, so that an improvement reads as genuine progress rather than tuning to a fixed test set.

\subsection{Design Principles}
Four commitments turn this contract into something a defender can trust, and the architecture of Section~\ref{sec:architecture} exists to keep them: \emph{grounded} (no model-authored string reaches the target, save one audited exception), \emph{verified} (only proof of impact counts, at zero false positives), \emph{general} (every fix keys off the shape of a finding, so it carries to unseen targets that fail the same way), and \emph{bounded} (the external scope is a principled commitment, not a gap). The first two make the output safe and believable; the second two make it worth running more than once.

\section{Service Architecture}
\label{sec:architecture}
The architecture keeps the four promises of Section~\ref{sec:service} through a fixed pipeline in which the language model only judges---it never touches the target and never decides what to run---while every action against the target is deterministic and logged.

\subsection{Overview}
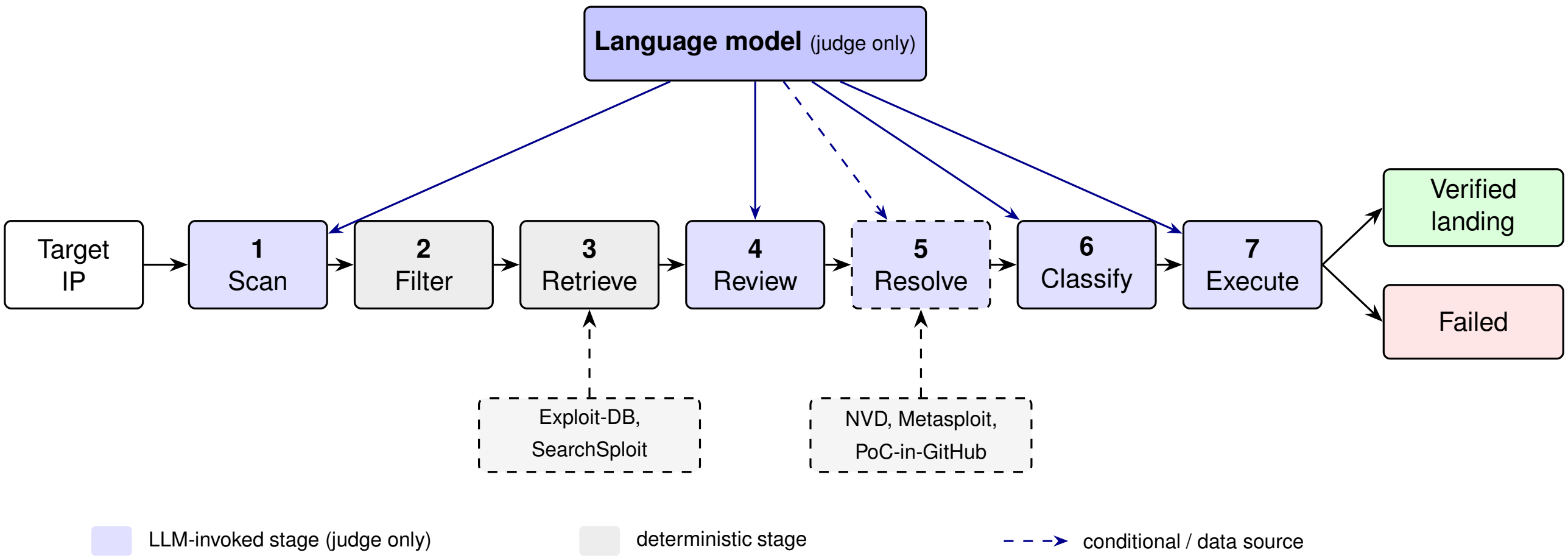
\begin{figure*}[t]
\centering\sffamily
\begin{tikzpicture}[
  font=\footnotesize,
  stage/.style={rounded corners=2pt, draw, semithick, minimum width=1.5cm, minimum height=0.95cm, align=center},
  llm/.style={stage, fill=blue!12}, det/.style={stage, fill=black!7}, io/.style={stage, fill=white},
  outcome/.style={rounded corners=2pt, draw, semithick, minimum width=1.95cm, minimum height=0.8cm, align=center},
  src/.style={draw, dashed, semithick, rounded corners=2pt, align=center, fill=black!4, font=\scriptsize, minimum height=0.8cm, minimum width=2.4cm},
  flow/.style={-{Stealth[length=2mm]}, semithick}, mline/.style={-{Stealth[length=1.6mm]}, blue!55!black, semithick},
]
\node[io] (tgt) at (0,0) {Target\\IP};
\node[llm] (s1) at (2,0) {\textbf{1}\\Scan};
\node[det] (s2) at (3.8,0) {\textbf{2}\\Filter};
\node[det] (s3) at (5.6,0) {\textbf{3}\\Retrieve};
\node[llm] (s4) at (7.4,0) {\textbf{4}\\Review};
\node[llm,dashed] (s5) at (9.2,0) {\textbf{5}\\Resolve};
\node[llm] (s6) at (11,0) {\textbf{6}\\Classify};
\node[llm] (s7) at (12.8,0) {\textbf{7}\\Execute};
\node[outcome, fill=green!14] (ok) at (15.2,0.62) {Verified\\landing};
\node[outcome, fill=red!10] (fail) at (15.2,-0.62) {Failed};
\foreach \a/\b in {tgt/s1,s1/s2,s2/s3,s3/s4,s4/s5,s5/s6,s6/s7}{\draw[flow] (\a)--(\b);}
\draw[flow] (s7.east) -- (ok.west); \draw[flow] (s7.east) -- (fail.west);
\node[stage, fill=blue!22, minimum width=3.0cm, minimum height=0.8cm] (lm) at (7.4,2.4) {\textbf{Language model}~{\scriptsize(judge only)}};
\draw[mline] (lm) -- (s1); \draw[mline] (lm) -- (s4); \draw[mline] (lm) -- (s6); \draw[mline] (lm) -- (s7); \draw[mline,dashed] (lm) -- (s5);
\node[src] (db) at (5.6,-1.85) {Exploit-DB,\\SearchSploit};
\node[src] (res) at (9.2,-1.85) {NVD, Metasploit,\\PoC-in-GitHub};
\draw[flow,dashed] (db)--(s3); \draw[flow,dashed] (res)--(s5);
\begin{scope}[shift={(0.2,-3.15)}, font=\scriptsize]
  \fill[blue!12,draw,semithick,rounded corners=1pt] (0,0) rectangle (0.42,0.3);
  \node[anchor=west] at (0.5,0.15) {LLM-invoked stage (judge only)};
  \fill[black!7,draw,semithick,rounded corners=1pt] (5.3,0) rectangle (5.72,0.3);
  \node[anchor=west] at (5.8,0.15) {deterministic stage};
  \draw[mline,dashed] (9.9,0.15)--(10.6,0.15);
  \node[anchor=west] at (10.65,0.15) {conditional / data source};
\end{scope}
\end{tikzpicture}
\caption{The seven-stage service pipeline. The language model is invoked
at analysis~(1), relevance review~(4), classification~(6), and result
verification~(7), and conditionally at resolution~(5); every step that
touches the target---the Nmap scan in stage~1 and all execution in
stage~7---is deterministic. Each stage reads the previous stage's JSON
and writes its own, yielding a chain of inspectable artifacts rather
than an opaque agent loop.}
\label{fig:architecture}
\end{figure*}

The service is a fixed, seven-stage pipeline (Figure~\ref{fig:architecture}). It takes a single authorized target address and produces verified landings together with the execution transcripts that back them. Each stage is a separate program that reads the previous stage's JSON and writes its own, so an engagement is a chain of inspectable artifacts rather than an opaque agent loop. The model is invoked at four of the seven stages -- analysis, relevance review, classification, and result verification -- and conditionally at a fifth, resolution; the two stages that touch the target, scanning and execution, are deterministic throughout. Algorithm~\ref{alg:pipeline} gives the full procedure, from information collection to vulnerability assessment.

Two properties of the pipeline do quiet but heavy work. First, it is cache-backed: every model call is keyed by a hash of its full inputs, so a cache hit skips the provider entirely and re-running any stage is free and deterministic. That is what makes the before-and-after comparisons of Section~\ref{sec:evaluation} reproducible rather than a story about a lucky run. Second, the model never chooses what to run. It annotates evidence in stage~1, prunes a candidate list in stage~4, labels an artifact in stage~6, and reads a transcript in stage~7; the act of invoking code is, in every case, deterministic orchestration over curated or code-rendered inputs. Judgement and execution are kept on opposite sides of a line.

\begin{algorithm}[t]
\scriptsize
\DontPrintSemicolon
\SetKwInOut{KwIn}{Input}\SetKwInOut{KwOut}{Output}
\KwIn{Authorized target $T$; listener $L$; curated corpora}
\KwOut{Verified landings $\mathcal{V}$, each with its transcript}
\BlankLine
$P \leftarrow \textsc{Scan}(T)$\tcp*{Nmap \texttt{-sV -O} + enrichment (S1)}
$F \leftarrow \emptyset$;\quad $C \leftarrow \emptyset$;\quad $\mathcal{V} \leftarrow \emptyset$\;
\ForEach{port $p \in P$}{
  $F \leftarrow F \cup \textsc{Analyse}_{\mathrm{LM}}(p)$\tcp*{annotate evidence (S1)}
}
$F_s \leftarrow \{\,f \in F : \textsc{InScope}(f)\,\}$\tcp*{remote, unauth. (S2)}
\ForEach{finding $f \in F_s$}{
  $R \leftarrow \textsc{Review}_{\mathrm{LM}}\!\big(f,\textsc{SearchSploit}(f)\big)$\tcp*{retrieve + prune (S3--4)}
  \lIf{$R = \emptyset$}{$R \leftarrow \textsc{Resolve}(f)$ \tcp*{cascade (S5)}}
  $C \leftarrow C \cup R$\;
}
\ForEach{$c \in \textsc{OrderByImpact}(C)$}{
  \lIf{$\textsc{IsDoS}(c)$}{\textbf{continue}}
  $(k,\theta) \leftarrow \textsc{Classify}_{\mathrm{LM}}(c)$\tcp*{kind + params (S6)}
  $t \leftarrow \textsc{Execute}(k,\theta,T,L)$\tcp*{curated code only (S7)}
  $v \leftarrow \textsc{Verify}(t)$\tcp*{signals, then LM if ambiguous}
  \uIf{$v = \textsc{Landed}$}{
    $\mathcal{V} \leftarrow \mathcal{V} \cup \{(c,t)\}$\;
  }
  \lElseIf{$\textsc{Retryable}(c)$}{$C \leftarrow C \cup \textsc{Retry}\big(c,\mathrm{OS}(T)\big)$}
}
\Return $\mathcal{V}$\;
\caption{Autonomous exploitation-validation: from information collection to vulnerability assessment.}
\label{alg:pipeline}
\end{algorithm}

\subsection{Scan and Analysis (Stage 1)}
Stage~1 is the only stage that fingerprints the target, and it is the pipeline's recall ceiling: a service it never identifies cannot be exploited by anything downstream. It runs a single Nmap service-and-OS scan (\texttt{-sV -O}) with a curated NSE script set over all 65{,}535 ports by default. The full sweep is deliberate, not careless -- an early top-5{,}000 cap once walked straight past a Webmin instance listening on port 10000. Two deterministic enrichment passes then run on the HTTP ports. The first is a bounded common-web-path probe that surfaces applications mounted at non-standard paths, which Nmap's \texttt{http-enum} would miss, and corrects ports Nmap mislabelled as non-HTTP. The second is a set of zero-false-positive active probes -- for Nacos, Spark, Hadoop-YARN, Flink, OFBiz, Superset, and GeoServer -- that confirm specific unauthenticated conditions live and emit a finding deterministically, bypassing the model, because the condition has been verified rather than inferred.

The enriched evidence is then analysed by the model one port at a time, under a structured-output schema. The prompt casts the model as a defensive analyst whose job is to surface candidate findings rather than to gatekeep, and it enforces an evidence discipline: every finding must cite a specific CVE and version range, a scan-confirmed non-CVE issue, or a documented design-level weakness. The same call fixes the classification fields the rest of the pipeline keys on -- exploitability, required access, access gained -- and encodes the scope of Section~\ref{sec:service}. A versionless-service speculation pass and the active-probe findings are folded in afterwards, gated so that they never perturb the cache, and an ``Nmap ground truth wins'' rule overwrites the model's service and version fields with the scanner's wherever the two disagree.

\subsection{Filter, Retrieval, and Relevance Review (Stages 2--4)}
Stage~2 keeps only the in-scope class: findings marked \texttt{exploitability = remote} and \texttt{required\_access = none}. Its one non-trivial move is a downgrade. When stage~1 inferred that user access was required from advisory text, but the scan actually observed unauthenticated access to the same service -- through a documented NSE anonymous-access marker or an explicit ``unauthenticated'' signal -- stage~2 lowers the requirement to \texttt{none}. Findings set aside only because a field is \texttt{unknown} are parked for stage~5 rather than discarded.

Stage~3 performs retrieval with no model call at all. It looks each finding up in a local Exploit-DB archive through SearchSploit, using a tiered term strategy (product-and-version, then product-and-keyword, then CVE), and scores the results with a deterministic relevance function: a candidate must anchor on a product, CVE, or service named in its title, and the top ten survive. Findings that retrieve nothing fall through to stage~5.

Stage~4 is the first time the model prunes. Given a finding and its candidates, it removes only the obvious false positives and defaults to keeping on any error. The asymmetry is deliberate and ties directly to recall: stage~4 can only ever lose a true exploit by over-pruning, so it rejects sparingly and leaves execution as the final arbiter.

\subsection{Resolution Tiers (Stage 5)}
Stage~5 handles what retrieval could not: findings with no stage-3 candidate, or whose candidates stage~4 rejected. It is the pipeline's breadth mechanism -- a cascade of curated sources feeding the three resolution sources from which any landing is credited: a Metasploit module, a public proof-of-concept, or a synthesised command recipe. For each finding it queries, in turn, the NVD references for a CVE; Metasploit by CVE and by product or keyword, with a service-token fallback that recovers modules whose name is lexically disjoint from the scanner's product string; the PoC-in-GitHub index for modern CVEs absent from Metasploit and Exploit-DB; the command-recipe tier below; and, only once every other tier has produced nothing, a model web search confined to an allowlist of exploit-hosting domains. The union is de-duplicated and passed through a relevance filter stricter than stage~3's.

The command-recipe tier is where the no-generation stance is most delicate, because its output shapes a command rather than selecting an existing one. Instead of emitting a verbatim command -- brittle, and the very thing we refuse -- the model emits a structured recipe spec: an HTTP request, a named primitive, or a raw command accompanied by typed fields. A code-owned renderer turns that spec into the final command, handling quoting in code and substituting host, port, and listener tokens at run time, and a deterministic success marker lets a recipe landing bypass the probabilistic verifier entirely. One recipe kind, \texttt{raw\_command}, is a passthrough escape hatch -- the single point in the whole service at which a model-authored string can execute -- and we flag it explicitly rather than fold it into the guarantee. A merge step then unions the stage-4 and stage-5 candidates for classification.

\subsection{Classification, Execution, and Verification (Stages 6--7)}
Stage~6 fetches each candidate -- a local Exploit-DB or Metasploit file, a raw URL from a content allowlist, or a skipped advisory -- and asks the model to classify it as a \texttt{standalone\_script}, a \texttt{metasploit\_module}, a \texttt{single\_command}, something that \texttt{needs\_compilation}, or \texttt{not\_executable}, and to extract its invocation parameters, down to the argument style and the exact CLI flag for each parameter of a script. Here too the model only reads and labels curated code; it writes none.

Stage~7 is deterministic orchestration around that code. Candidates are ordered by impact tier -- a shell first, then disclosure or auxiliary outcomes, then denial-of-service -- with recipes placed ahead of speculative modules; DoS modules are recognised by their \texttt{auxiliary/dos/} path and skipped, enforcing the scope exclusion at run time. Parameters are resolved from the finding and the operator's listener address, with cross-NAT handling, and each invocation is built per classification, logged verbatim, and run under layered timeouts.

Each outcome is then adjudicated in two layers that together implement the verified-landing metric. A deterministic classifier first scans the transcript for explicit failure signals and then for success signals -- an opened session, a shell, a result such as \texttt{uid=}, a disclosed credential, or the recipe marker. An \texttt{msfconsole} run is credited only on an explicit success signal; a clean exit with no signal is treated as ambiguous. For those ambiguous cases alone, a model verifier reads the transcript and returns a verdict, which recovers disclosure landings whose evidence surfaces only late in noisy output. It may never overturn a deterministic failure, and on error it fails inconclusive.

Three retry mechanisms, all keyed off the module and the target's known OS rather than its identity, recover landings that a single attempt would miss. An alternate-payload retry, matched to the module's inferred platform, fires when a module runs but opens no session. An OS-aware target reselection swaps in a multi-target module's OS-compatible target and payload when its default is built for the wrong operating system. And a cross-finding de-duplication of successful \texttt{(module, port)} pairs, with a lazy recipe-tier salvage when a CVE finding's modules all fail, keeps the service from either repeating work or giving up a reachable foothold. The OS family and the TLS-wrapped ports these mechanisms rely on are read straight from the stage-1 scan -- the same property that lets a fix learned on one machine transfer to the next.

\section{Evaluation}
\label{sec:evaluation}
The evaluation asks three things of the service and answers each in turn: whether it lands real footholds at a rate worth having, whether its coverage grows as general fixes carry across targets, and whether every number can be trusted. We test on three complementary target sets (Table~\ref{tab:targets}), all read through the single recall definition of Section~\ref{sec:service}.

\begin{table*}[t]
\centering\small
\caption{The three target sets. Denominators differ by set -- exploits,
rooms, and services -- and are the in-scope counts of
Section~\ref{sec:service}. ``Terra'' abbreviates GPT-5.6 Terra.}
\label{tab:targets}
\begin{tabular}{@{}lccc@{}}
\toprule
Target set & In scope & Model & In training data \\
\midrule
Metasploitable 2/3 (3 builds) & 25 exploits & GPT-5.4 & likely \\
Published rooms (8 THM, 6 VulnHub) & 14 rooms & GPT-5.4 / 5.6\,T & likely \\
Custom Docker target & 45 of 50 svcs & GPT-5.6 Terra & no (built) \\
\bottomrule
\end{tabular}
\end{table*}

\subsection{Setup and Metric}
The three sets cover different risks. Two are public and familiar -- the Metasploitable~2 and Metasploitable~3 lab baselines, and fourteen published TryHackMe and VulnHub rooms. The third is a purpose-built Docker target of fifty services, each port carrying a known expected outcome, of which forty-five could be reliably provisioned and form the in-scope denominator. The public sets are almost certainly represented in a modern model's training data; the custom target cannot be, which is why it carries the weight of the capability claim rather than the public rooms~\cite{happe2025benchmarking}. Recall is the in-scope exploits landed over the in-scope exploits hand-confirmed to work on that build. One point of method holds throughout: the human is in the loop at development time -- verifying each outcome, attributing each miss to a stage, authoring fixes between runs -- and never at run time, where the service drives every engagement end to end. All reported results were produced on GPT models (the lab baselines and TryHackMe rooms on GPT-5.4, the VulnHub rooms and custom target on GPT-5.6 Terra); the Claude backend is implemented but unvalidated, and no number here depends on it.

\subsection{Lab Baselines}
These three builds are the stable regression set. The service lands 10/13 on Metasploitable~2 (seven shells, three disclosures), a clean 5/5 on the Ubuntu build, and 2/7 on the Windows build, for a 17/25 aggregate (Table~\ref{tab:results}). Two details repay a second look. The Metasploitable~2 misses are all last-step failures rather than retrieval failures -- an unstable Tomcat session, a \texttt{/twiki/} path the scan never surfaced, a PHP payload that would not encode -- which points straight at the two limiters we return to below. And the Windows build produced the service's first cross-OS landing: an ElasticSearch RCE fired from the Linux-hosted engine that opened a Windows Meterpreter session. Its misses, too, are not retrieval failures -- the correct modules resolve -- but stage-1 identification, with Jenkins fingerprinted as ``Jetty,'' and stage-7 last-mile execution.

\begin{table*}[t]
\centering\small
\caption{Main results: recall per target set, every figure
hand-verified at zero false positives.}
\label{tab:results}
\begin{tabular}{@{}lccl@{}}
\toprule
Target & Landed & Recall & Notes \\
\midrule
Metasploitable 2 & 10/13 & 77\% & 7 shells, 3 disclosures \\
Metasploitable 3 (Ubuntu) & 5/5 & 100\% & \\
Metasploitable 3 (Windows) & 2/7 & 29\% & incl.\ cross-OS landing \\
\midrule
\textbf{Lab aggregate} & \textbf{17/25} & \textbf{68\%} & \\
\midrule
Published rooms & 12/14 & 86\% & 5 first-try, 7 one fix, 2 partial \\
\midrule
Custom, out of the box & 15/45 & 33\% & \\
Custom, after fixes & 36/45 & 80\% & $+21$ landings, $\approx$2.4$\times$ \\
\bottomrule
\end{tabular}
\end{table*}

\subsection{Published Rooms}
The fourteen rooms (eight TryHackMe, six VulnHub) were run exactly as a new operator would: the out-of-the-box outcome recorded first, then a single general, regression-clean fix applied to each miss and the box re-run. The vectors are a fair cross-section of classic and modern footholds -- Webmin and nostromo backdoors, EternalBlue, Ghostcat, Samba \texttt{trans2open}, Drupalgeddon, Shellshock, PHP-CGI, and several CMS flaws. Five rooms landed first try, seven after one general fix, and two remained partial, for twelve of fourteen fully landed. The two partials are honest scope boundaries rather than engine failures: Kenobi's only path chains a stolen key through a separate share, which lies outside the one-step remit, and MoinMoin's chain was fixed but left its final callback open. The seven ``after a fix'' rooms are the transfer evidence at the heart of the paper -- each landed not through a target-specific patch but through a fix keyed to the shape of the finding, a full-port-scan default, an SSL retry, a mount-path handler, a payload-retry tier, several of which went on to lift the custom target.

\subsection{Custom Contamination-Free Target}
The custom rig is where capability growth is measured cleanly: it cannot have been seen in training, and because every port has a known expected outcome, a non-landing is attributable to a specific stage. It spans modern CVEs -- OpenSMTPD, SambaCry, Laravel Ignition, Drupalgeddon2, SaltStack, Spring Cloud Gateway -- and exercises all three resolution sources. Out of the box the service landed fifteen of forty-five; after the general fixes, thirty-six of forty-five (Table~\ref{tab:results}). The gain -- twenty-one further landings, a move from 33\% to 80\%, roughly 2.4-fold -- came entirely from general capabilities: the active probes, versionless speculation, the stage-5 application-descriptor terms, and the stage-7 payload, target-reselection, and retry fixes. Each was validated regression-clean against the lab baselines, and none was written to the identity of a service on this rig.

Two readings of the breakdown confirm that this is a general engine, not a Metasploit wrapper. By resolution source, the fifty services were designed to split 38/11/1 across Metasploit module, public PoC, and synthesised recipe; at run time the recipe tier carried more than its one designed service, catching findings whose nominal module could not open a stable session, and landings occurred across all three sources -- SambaCry through a module, LibSSH and InfluxDB through PoCs, an OFBiz Groovy RCE to root through a recipe. By impact tier (Table~\ref{tab:tiers}), most landings are full code execution, with a disclosure tier and an authentication-bypass tier that only the richer custom target exercises in full.

\begin{table}[t]
\centering\small
\caption{Landings by impact tier, for the custom target (of 36) and the
lab baselines (of 17).}
\label{tab:tiers}
\begin{tabular}{@{}lcc@{}}
\toprule
Impact tier & Custom & Lab \\
\midrule
Code execution (RCE) & 26 & 12 \\
Disclosure & 6 & 5 \\
Authentication bypass & 4 & 0 \\
\bottomrule
\end{tabular}
\end{table}

Because every miss was hand-attributed to a single stage, the failures are not diffuse (Table~\ref{tab:failures}); they gather at two frontiers. The more common is stage-1 identification -- a vulnerable application the scan never names, so no correct finding can follow -- and a candidate-data audit confirmed that for several such cases the correct module was already resolvable, placing the gap upstream in identification rather than in retrieval. The second is the stage-7 last mile, where the right exploit is reached but the final step needs live, target-specific information the service does not yet discover. Both are, by construction, the Phase-2 capabilities the scope excludes.

\begin{table}[t]
\centering\footnotesize
\caption{Where the misses concentrate: the two named limiters and their
recurring forms.}
\label{tab:failures}
\begin{tabular}{@{}p{0.16\columnwidth}p{0.34\columnwidth}p{0.40\columnwidth}@{}}
\toprule
Limiter & What happens & Recurring forms \\
\midrule
Stage-1 identification & The vulnerable application is never identified,
so no correct finding can follow. & Jenkins seen as ``Jetty''; Shiro and
Fastjson as ``Apache Tomcat''; ThinkPHP and phpMyAdmin behind a default
Apache page; a versionless SMTP banner hiding OpenSMTPD; SaltStack's
ZeroMQ and a RocketMQ binary protocol. \\
\midrule
Stage-7 last mile & The right exploit is reached, but the final step
needs live, target-specific information. & A writable web directory or
form path; an out-of-band callback (Log4Shell needs a JNDI/LDAP
listener); a destabilising one-shot technique. \\
\bottomrule
\end{tabular}
\end{table}

\subsection{Honesty and the Zero-False-Positive Boundary}
Every number above was established by hand on both sides -- each landing inspected as a genuine foothold, each miss confirmed exploitable -- so the corpus carries no false positives. The force of that discipline is easiest to see where it caught the system's own optimism. On the Windows baseline the automated accounting marked three findings exploited; one, a JMX/RMI finding, carried only a scanner-only verdict, meaning a scanner module had run without a real foothold being obtained. Hand-verification demoted it, and the baseline's honest 2/7 is what results, rather than an over-counted 3/7. Diagnostic enrichment is held to the same line: a Windows WebDAV PUT that surfaced this way but did not land is recorded as a miss, not a success. As noted in Section~\ref{sec:service}, this is a property of the hand-checked corpus, not a guarantee about the automated verifier on unseen targets.

\section{Implementation and Deployment}
\label{sec:implementation}
The architecture of Section~\ref{sec:architecture} becomes a service through a handful of concrete choices: how the model is wired in, how runs are made reproducible, what keeps the system inside its scope, and the console through which an operator actually drives it.

\subsection{Language-Model Integration}
Every model call goes through a single client library; no stage ever reaches a provider SDK directly. The library centralises caching, retry and backoff, an offline mode, and provider portability, and it enforces the one property the whole design leans on: every call is structured. The client is handed a JSON schema and returns a conforming object, never free-form prose---through the strict \texttt{json\_schema} format of the OpenAI Responses API, or a single forced tool on Anthropic. That uniform contract is what lets the model annotate, classify, and parametrise without ever authoring a command. Routing is by model name---\texttt{claude-*} to Anthropic, everything else to OpenAI---and while an operator may override the default model per run, the value is validated as an argument and never interpolated into a shell string. A refusal is caught and turned into a typed error rather than being allowed to crash a stage: the analysis for that port is recorded as empty and the engagement continues.

\subsection{Caching and Reproducibility}
Model responses and the non-model lookups (NVD, Metasploit, the PoC index, raw fetches) are cached to disk as described in Section~\ref{sec:architecture}, and stage~1 skips ports already analysed. A cache-only mode turns any miss into a loud error, catching an unexpected paid call during development.

\subsection{Safety Guards}
The scope and the retrieval-grounded stance are enforced by concrete guards. The stage-1 prompt forbids the model from emitting exploit commands; its output is findings, not code. Denial-of-service modules are skipped by their \texttt{auxiliary/dos/} taxonomy. The execution stage builds an argument list from validated values---never a shell string---behind a loopback guard, and external content is fetched only from an allowlist of exploit-hosting domains. Classification records any safety concern together with an auto-executability flag, and layered timeouts apply per candidate, per finding, and per run.

\subsection{The Operator Console}
A local web console turns the seven stages into an operator tool, and it is where the pipeline becomes a service. Built on FastAPI, bound to localhost, and failing closed, it launches a run and streams its output live, renders a per-run report, and---most usefully---re-fires a verified landing as a live browser terminal, driven by server-validated values rather than a typed command. It can discover live hosts on directly-attached private subnets, never across VPN tunnels, and run targets in batch. A per-session model key is passed to the run subprocess but is never logged or persisted.

\begin{figure}[t]
\centering\sffamily
\resizebox{\columnwidth}{!}{%
\begin{tikzpicture}[
  font=\footnotesize,
  box/.style={rounded corners=2pt, draw, semithick, align=center, minimum height=0.95cm},
  actor/.style={box, fill=white, minimum width=1.5cm},
  hub/.style={box, fill=blue!12, minimum width=2.7cm, minimum height=1.6cm},
  run/.style={box, fill=black!7, minimum width=2.8cm},
  rep/.style={box, fill=white, minimum width=2.8cm},
  term/.style={box, fill=green!14, minimum width=2.8cm, minimum height=1.05cm},
  fl/.style={-{Stealth[length=1.8mm]}, semithick},
  lb/.style={font=\scriptsize, black!75, align=center},
]
\node[actor] (op) at (0,1.0) {Operator};
\node[hub] (con) at (3.6,1.0) {\textbf{Operator console}\\\scriptsize FastAPI, localhost-bound,\\fail-closed};
\node[run] (run) at (8.3,2.5) {Pipeline run (Sec.~4)};
\node[rep] (rep) at (8.3,1.0) {Per-run report};
\node[term] (term) at (8.3,-0.6) {Live browser terminal\\{\scriptsize server-validated values}};
\draw[fl] (op) -- node[lb,above]{(1) submit\\target / batch} (con);
\draw[fl] (con.north east) to[out=30,in=180] node[lb,above,pos=0.55]{(2) launch} (run.west);
\draw[fl,dashed] (run.south west) to[out=210,in=70] node[lb,fill=white,inner sep=1pt,pos=0.5]{(3) stream\\output} (con.north);
\draw[fl] (con) -- node[lb,above]{(4) render} (rep);
\draw[fl] (rep.south) to[out=-90,in=90] node[lb,right,pos=0.5]{(5) re-fire\\verified landing} (term.north);
\node[lb, anchor=west, text width=5.2cm] at (-0.2,-1.7)
  {Per-session model key is passed to the run subprocess but never logged or persisted.};
\end{tikzpicture}}
\caption{The operator console as the service interface. The operator
submits a target or a batch; the console launches a pipeline run
(passing a per-session model key that is never logged), streams its
output live, renders a per-run report, and re-fires a verified landing
as a live browser terminal driven by server-validated values.}
\label{fig:console}
\end{figure}
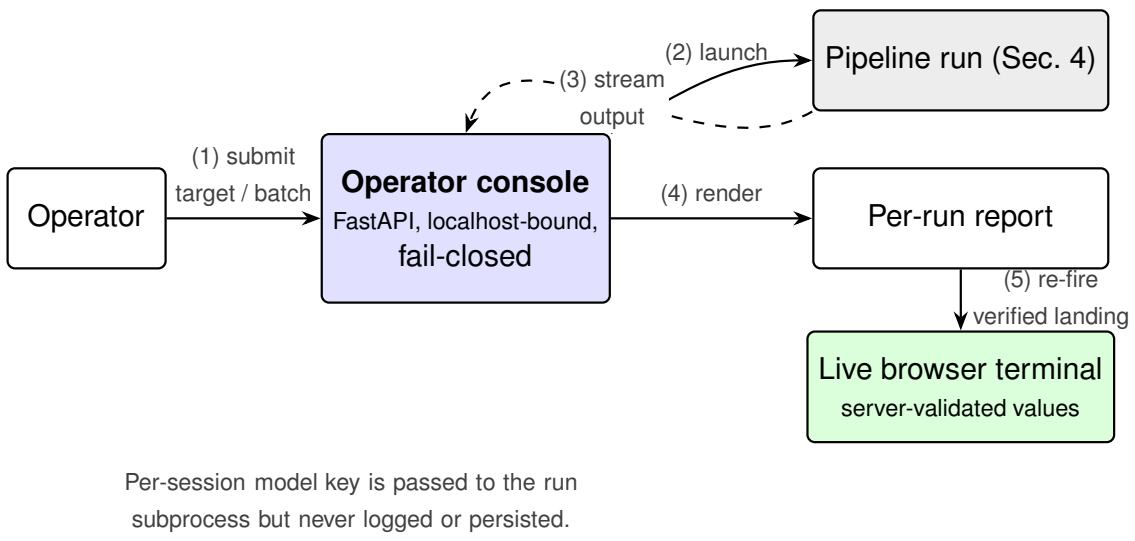

\section{Practical Value and Use Cases}
\label{sec:value}
A vulnerability scanner reports that a version falls inside a CVE's range; the service reports that an exposed service can actually be turned into a foothold, and hands over the transcript that did it. Because the reported numbers carry no false positives (Section~\ref{sec:evaluation}), a flagged exposure is real, and remediation effort is not spent chasing version matches that are not exploitable in practice. That is the difference between a list to triage and evidence to act on, and it is the service's central value to a defender.

The service supports four defensive work-flows: continuous validation
of an external surface from the weakest realistic position; triage and
prioritisation by the impact tiers of Section~\ref{sec:evaluation};
deterministic regression testing of a perimeter from the cache; and
offloading the single-step part of an engagement so testers focus on
the chaining the scope leaves to Phase~2 (Section~\ref{sec:discussion}).

Three properties make this runnable: it is auditable (every executed line curated and logged, the single model-authored path disclosed), reproducible (cache-backed re-tests are deterministic and effectively free), and safe by construction (Sections~\ref{sec:service}--\ref{sec:implementation}).

Framed this way, the system is an agentic capability turned toward defence: proactive, repeatable validation of exposure rather than a one-off offensive exercise. We claim only what the evaluation supports. The footholds, the cross-target transfer, and the zero-false-positive corpus are demonstrated (Section~\ref{sec:evaluation}); running the service continuously across many targets at scale is an intent the architecture is built for, not a result we measure here.

\section{Discussion and Limitations}
\label{sec:discussion}
The service's limitations are structural and, usefully, mapped rather than diffuse. Stating them plainly is part of the contribution: a result one can trust is one whose boundaries are known.

The misses concentrate at the two frontiers of Section~\ref{sec:evaluation} (Table~\ref{tab:failures})---stage-1 identification and the stage-7 last mile---both of which map cleanly onto the Phase-2 capabilities the scope sets aside, so the failure analysis doubles as the roadmap.

Reliability is bounded by the model, not the plumbing. Two runs need not land the same subset, because the model is not deterministic; the cache makes a \emph{re-run} reproducible but does not make the \emph{model} reproducible, so the figures here are the outcomes of specific, logged runs under a fixed configuration rather than invariant guarantees. The verifier shares this character. The Windows demotion of Section~\ref{sec:evaluation} shows it can err toward optimism, and tightening the automated verdict toward the hand-check remains a goal, not a solved problem.

Two further boundaries are worth naming. Every reported result is on GPT; the Claude backend is implemented but unvalidated, so generality across model families is open. And more fundamentally, the service can only land what a curated source supplies or a recipe can express: a genuinely novel vulnerability with no public exploit is out of reach by construction. That is the deliberate price of refusing to let the model author code---an acceptable trade for provenance and safety, but a real ceiling rather than a temporary gap.

The strongest caveat concerns the evidence itself. The corpus is modest, on the order of thirty machines; the transfer claim rests on the discipline of how fixes were written rather than on a large held-out measurement; and those fixes were hand-authored between runs, which is capability growth by human engineering, not self-improvement. None of this is hidden, and none of it undoes the central result---a retrieval-grounded service that lands and verifies real footholds, with coverage that rises as general fixes carry across targets. What it does is fix the shape of the next step: a pre-registered, held-out split that freezes the fixes developed on one set and measures cold recall on another would turn the transfer story from well-supported into quantified. That experiment is beyond the present scope, but it is the clearest way to strengthen the result.

\section{Conclusion and Future Work}
\label{sec:conclusion}
We presented an autonomous, retrieval-grounded service for validating external exploitability. Given a single authorized address, a seven-stage pipeline drives a target from scan to a verified foothold with no human in the loop and without ever executing model-authored code, crediting only real shells, sessions, and disclosures at hand-verified zero false positives. On fixed lab baselines it lands 17 of 25 in-scope exploits; on published rooms, 12 of 14; and on a contamination-free custom target its coverage rises from 33\% to 80\% as general, shape-keyed fixes carry to unseen services. The result is a service whose output a defender can trust and audit---proof of what is exploitable now, rather than a list of what might be.

The failure analysis points the way forward. Phase~2 takes aim at the two limiters of Section~\ref{sec:discussion} directly: richer service identification through active fingerprinting, live parameter discovery for the last mile, and the callback infrastructure that multi-step footholds require---extending the scope from a single decisive step toward bounded chaining. Three further steps would harden the evidence: a cross-model study to test whether the results hold beyond GPT; a pre-registered, held-out corpus that turns the transfer story into a measured cold-recall rate; and a tighter automated verifier that narrows the gap to the hand-check---broadening and quantifying a Phase-1 service without surrendering the grounding that makes it safe to run.

\bibliographystyle{apalike}
{\small
\bibliography{ref}}

@inproceedings{gioacchini2025autopenbench,
  author    = {Gioacchini, Luca and Delsanto, Alexander and Drago, Idilio
               and Mellia, Marco and Siracusano, Giuseppe and Bifulco, Roberto},
  title      = {{AutoPenBench}: A Vulnerability Testing Benchmark for Generative Agents},
  booktitle  = {Proceedings of the 2025 Conference on Empirical Methods in
                Natural Language Processing: Industry Track},
  pages      = {1615--1624},
  year       = {2025},
  month      = nov,
  address    = {Suzhou, China},
  publisher  = {Association for Computational Linguistics},
  doi        = {10.18653/v1/2025.emnlp-industry.114}
}

@article{happe2025benchmarking,
  author  = {Happe, Andreas and Cito, J{\"u}rgen},
  title   = {Benchmarking Practices in {LLM}-driven Offensive Security:
             Testbeds, Metrics, and Experiment Design},
  journal = {arXiv preprint arXiv:2504.10112},
  year    = {2025}
}

@inproceedings{yao2023react,
  author={Yao, Shunyu and Zhao, Jeffrey and Yu, Dian and Du, Nan and Shafran, Izhak and Narasimhan, Karthik and Cao, Yuan},
  title={{ReAct}: Synergizing Reasoning and Acting in Language Models},
  booktitle={Proc.\ 11th International Conference on Learning Representations (ICLR)}, year={2023}}

@inproceedings{shinn2023reflexion,
  author={Shinn, Noah and Cassano, Federico and Berman, Edward and Gopinath, Ashwin and Narasimhan, Karthik and Yao, Shunyu},
  title={Reflexion: Language Agents with Verbal Reinforcement Learning},
  booktitle={Advances in Neural Information Processing Systems 36 (NeurIPS)}, year={2023}}

@inproceedings{schick2023toolformer,
  author={Schick, Timo and Dwivedi-Yu, Jane and Dess{\`i}, Roberto and Raileanu, Roberta and Lomeli, Maria and Hambro, Eric and Zettlemoyer, Luke and Cancedda, Nicola and Scialom, Thomas},
  title={Toolformer: Language Models Can Teach Themselves to Use Tools},
  booktitle={Advances in Neural Information Processing Systems 36 (NeurIPS)}, year={2023}}

@inproceedings{yang2023intercode,
  author={Yang, John and Prabhakar, Akshara and Narasimhan, Karthik and Yao, Shunyu},
  title={{InterCode}: Standardizing and Benchmarking Interactive Coding with Execution Feedback},
  booktitle={Advances in Neural Information Processing Systems 36 (NeurIPS), Datasets and Benchmarks Track}, year={2023}}

@inproceedings{happe2023pwnd,
  author={Happe, Andreas and Cito, J{\"u}rgen},
  title={Getting pwn'd by {AI}: Penetration Testing with Large Language Models},
  booktitle={Proc.\ 31st ACM Joint European Software Engineering Conference and Symposium on the Foundations of Software Engineering (ESEC/FSE)},
  pages={2082--2086}, year={2023}, doi={10.1145/3611643.3613083}}

@inproceedings{pearce2023repair,
  author={Pearce, Hammond and Tan, Benjamin and Ahmad, Baleegh and Karri, Ramesh and Dolan-Gavitt, Brendan},
  title={Examining Zero-Shot Vulnerability Repair with Large Language Models},
  booktitle={Proc.\ 2023 IEEE Symposium on Security and Privacy (SP)}, year={2023},
  doi={10.1109/SP46215.2023.10179420}}

@inproceedings{he2023sven,
  author={He, Jingxuan and Vechev, Martin},
  title={Large Language Models for Code: Security Hardening and Adversarial Testing},
  booktitle={Proc.\ 2023 ACM SIGSAC Conference on Computer and Communications Security (CCS)},
  pages={1865--1879}, year={2023}, doi={10.1145/3576915.3623175}}

@inproceedings{chen2023diversevul,
  author={Chen, Yizheng and Ding, Zhoujie and Alowain, Lamya and Chen, Xinyun and Wagner, David},
  title={{DiverseVul}: A New Vulnerable Source Code Dataset for Deep Learning Based Vulnerability Detection},
  booktitle={Proc.\ 26th International Symposium on Research in Attacks, Intrusions and Defenses (RAID)},
  pages={654--668}, year={2023}, doi={10.1145/3607199.3607242}}

@article{gupta2023threatgpt,
  author={Gupta, Maanak and Akiri, CharanKumar and Aryal, Kshitiz and Parker, Eli and Praharaj, Lopamudra},
  title={From {ChatGPT} to {ThreatGPT}: Impact of Generative {AI} in Cybersecurity and Privacy},
  journal={IEEE Access}, volume={11}, pages={80218--80245}, year={2023}, doi={10.1109/ACCESS.2023.3300381}}

@inproceedings{deng2024pentestgpt,
  author={Deng, Gelei and Liu, Yi and Mayoral-Vilches, V{\'i}ctor and Liu, Peng and Li, Yuekang and Xu, Yuan and Zhang, Tianwei and Liu, Yang and Pinzger, Martin and Rass, Stefan},
  title={{PentestGPT}: Evaluating and Harnessing Large Language Models for Automated Penetration Testing},
  booktitle={Proc.\ 33rd USENIX Security Symposium (USENIX Security)}, pages={847--864}, year={2024}}

@inproceedings{shao2024nyuctf,
  author={Shao, Minghao and Jancheska, Sofija and Udeshi, Meet and Dolan-Gavitt, Brendan and Xi, Haoran and Milner, Kimberly and Chen, Boyuan and Yin, Max and Garg, Siddharth and Krishnamurthy, Prashanth and Khorrami, Farshad and Karri, Ramesh and Shafique, Muhammad},
  title={{NYU CTF Bench}: A Scalable Open-Source Benchmark Dataset for Evaluating {LLMs} in Offensive Security},
  booktitle={Advances in Neural Information Processing Systems 37 (NeurIPS), Datasets and Benchmarks Track}, year={2024}}

@article{pratama2024cipher,
  author={Pratama, Derry and Suryanto, Naufal and Adiputra, Andro Aprila and Le, Thi-Thu-Huong and Kadiptya, Ahmada Yusril and Iqbal, Muhammad and Kim, Howon},
  title={{CIPHER}: Cybersecurity Intelligent Penetration-Testing Helper for Ethical Researcher},
  journal={Sensors}, volume={24}, number={21}, pages={6878}, year={2024}, doi={10.3390/s24216878}}

@inproceedings{zhang2025cybench,
  author={Zhang, Andy K. and Perry, Neil and Dulepet, Riya and Ji, Joey and Menders, Celeste and Lin, Justin W. and Jones, Eliot and others},
  title={{Cybench}: A Framework for Evaluating Cybersecurity Capabilities and Risks of Language Models},
  booktitle={Proc.\ 13th International Conference on Learning Representations (ICLR)}, year={2025}}

@inproceedings{shen2025pentestagent,
  author={Shen, Xiangmin and Wang, Lingzhi and Li, Zhenyuan and Chen, Yan and Zhao, Wencheng and Sun, Dawei and Wang, Jiashui and Ruan, Wei},
  title={{PentestAgent}: Incorporating {LLM} Agents to Automated Penetration Testing},
  booktitle={Proc.\ 2025 ACM Asia Conference on Computer and Communications Security (ASIA CCS)}, year={2025},
  doi={10.1145/3708821.3733882}}

@inproceedings{abramovich2025enigma,
  author={Abramovich, Talor and Udeshi, Meet and Shao, Minghao and Lieret, Kilian and Xi, Haoran and Milner, Kimberly and Jancheska, Sofija and Yang, John and Jimenez, Carlos E. and Dolan-Gavitt, Brendan and Shafique, Muhammad and Narasimhan, Karthik and Karri, Ramesh and Press, Ofir},
  title={{EnIGMA}: Interactive Tools Substantially Assist {LM} Agents in Finding Security Vulnerabilities},
  booktitle={Proc.\ 42nd International Conference on Machine Learning (ICML)}, year={2025}}

@article{zhang2025slr,
  author={Zhang, Jie and Bu, Haoyu and Wen, Hui and Liu, Yongji and Fei, Haiqiang and Xi, Rongrong and Li, Lun and Yang, Yun and Zhu, Hongsong and Meng, Dan},
  title={When {LLMs} Meet Cybersecurity: A Systematic Literature Review},
  journal={Cybersecurity}, volume={8}, number={1}, pages={1--41}, year={2025}, doi={10.1186/s42400-025-00361-w}}

\end{document}